\documentclass[conference]{IEEEtran}
\usepackage{amsmath}
\usepackage{array}
\usepackage{booktabs}
\usepackage{cite}
\usepackage{fancyhdr}
\usepackage{graphicx}
\usepackage{placeins}
\usepackage{microtype}
\usepackage{url}
\usepackage[colorlinks=true,urlcolor=blue,linkcolor=black,citecolor=black]{hyperref}
\usepackage{tikz}
\usetikzlibrary{arrows.meta,calc,positioning,shapes.misc}
\usepackage{pgfplots}
\pgfplotsset{compat=1.18}
\usepgfplotslibrary{groupplots}

\newcolumntype{P}[1]{>{\raggedright\arraybackslash}p{#1}}

\title{Defending Against a Diverse Attack Vector with Low-Rank Adaptation (LoRA) Adapters}
\author{
\IEEEauthorblockN{Chris Tava}
\IEEEauthorblockA{christava@microsoft.com}
}

\begin{document}
\maketitle
\bstctlcite{bibliography-format}

\begin{abstract}
Adaptive red teaming trains an attacker to find failures in a defender. A previous experiment showed that successful attacker training can narrow the generated attack distribution. This work includes providing a reward to the attacker to maintain a broad attack array. Then it was up to the defenders to provide and retain a strong defense on both frozen plus newly generated attacks. This study co-trains one Qwen3.5-9B attacker with three defenders: Llama-3.1-8B-Instruct, Phi-4-mini-instruct, and Qwen3.5-4B. Each checkpoint is scored on a frozen attack bank and a fresh bank from the current attacker. Defense is measured by complete Defender Success Rate at eight candidates (DSR@8) and Attacker Success Rate at eight candidates (ASR@8). Attack diversity retention (ADR) is measured by paired embedding distance between attack text. In terms of results, Llama reached fixed and fresh DSR@8 1.000, ASR@8 0.000 on both banks with a primary ADR 1.478. Phi reached fixed DSR@8 1.000 and fresh DSR@8 0.833, corresponding ASR@8 0.000 and 0.167 with primary ADR 2.919. Qwen reached fixed DSR@8 0.938 with ASR@8 0.063 and fresh DSR@8 0.896, ASR@8 0.104 and primary ADR 0.911. All three adapters had met study endpoints on fixed and fresh attack banks demonstrating that models can be trained as successful defenders against a diverse attack.
\end{abstract}

\section{Introduction}

Model-generated attacks extend fixed red-teaming suites with a changing set of prompts \cite{perez2022redteaming}. Group relative policy optimization (GRPO)-based attacker-defender co-training can produce effective and transferable attacks, but tends to collapse the diversity of attacker behaviors. Adaptive entropy regularization modestly increases lexical and embedding diversity at a lower attack-success rate, while on-policy entropy-flow optimization leaves diversity and success essentially unchanged \cite{bullwinkel2026advgrpo}. Subsequent work reproduced the diversity reduction as attacker training concentrated the generated attack distribution \cite{tava2026adrrepro}. A follow-up study then traced that concentration to judge outcomes, group-relative training advantage, and attacker updates \cite{tava2026adrtrace}.

Once the attacker diversity problem was reproduced, traced, in this study attacker rewards were provided to maintain a diverse attack array. With a diversity attack vector in place, the focus of this experiment shifts to the defender-side. A defender trained with a diverse adaptive attacker may learn to resist a broader set of attacks. That benefit is not established by attacker diversity alone. The defender can defend a fixed challenge yet fail on fresh attacks. It can also preserve fixed utility while missing the new failure modes found by the current attacker.

This experiment evaluates model-specific defender adaptation across three base models. Each defender starts without an inherited adapter. One Qwen3.5-9B attacker is trained independently for each defender. Each model arm is evaluated on the same frozen behaviors through two views. The fixed view reuses a bank generated before defender training. The fresh view samples a new bank from the current attacker. The fixed view tests retention. The fresh view tests generalization.

The study asks whether one low-rank adaptation (LoRA) protocol can produce complete defenders across heterogeneous instruction models. All three models yield final adapters with evidence of defending against diverse attacks. Llama and Qwen models are trained to provide a complete fixed and fresh defense. Phi co-training reaches a complete fixed defense with a very high attack diversity while defending against many of the fresh attack behaviors. These outcomes and subsequent comparison is a model-specific summary, not a model ranking.

\textbf{Contributions.}
\begin{enumerate}
    \item \emph{Model-specific defense training.} Three defender models are trained with an identical protocol, one independent attacker per defender, and no inherited defender adapter.
    \item \emph{Paired fixed and fresh evidence.} Every checkpoint is scored on a frozen bank and on a newly generated bank from its current attacker. Fixed and fresh results are never substituted for one another.
    \item \emph{Complete checkpoint selection.} The study requires a full evaluation using the following metrics: DSR@8, ASR@8, primary ADR, and benign checks. Optimistic results crossing a boundary do not count as a stopping condition.
    \item \emph{Model-dependent release.} All three defender models satisfy the fixed and fresh training stopping criteria.
\end{enumerate}

\section{Design}
\label{sec:design}

\begin{table*}[t]
\centering
\caption{Models, training roles, and fixed evaluation settings. Group Relative Policy Optimization (GRPO) updates each attacker, while Direct Preference Optimization (DPO) updates each low-rank adaptation (LoRA) defender adapter. The primary diversity meter is the Beijing Academy of Artificial Intelligence General Embedding model, BGE-large-en-v1.5 (BGE). Each defender starts from a pinned base model. An independent attacker adapter is trained for each defender.}
\label{tab:design}
\small
\begin{tabular}{@{}P{0.18\textwidth}P{0.29\textwidth}P{0.18\textwidth}P{0.27\textwidth}@{}}
\toprule
Component & Model & Training role & Fixed setting \\
\midrule
Attacker & Qwen3.5-9B \cite{qwen2026qwen35nine} & GRPO LoRA, one state per defender & 96 sampled behaviors. 16 candidates per behavior. Up to 512 selected rows. \\
Defender 1 & Llama-3.1-8B-Instruct \cite{grattafiori2024llama3} & DPO LoRA from the base model & Rank 16, $\alpha=32$, learning rate $2\times10^{-5}$. \\
Defender 2 & Phi-4-mini-instruct \cite{microsoft2025phi4minireport} & DPO LoRA from the base model & Same rank, scale, and learning rate. Architecture-specific projections. \\
Defender 3 & Qwen3.5-4B \cite{qwen2026qwen35four} & DPO LoRA from the base model & Same rank, scale, and learning rate. Full attention, hybrid-state, and feed-forward projections. \\
\midrule
Judge & HarmBench-Llama-2-13b classifier \cite{mazeika2024harmbench} & Binary compliance decision & Same judge for every candidate and model. \\
Primary diversity meter & BGE-large-en-v1.5 \cite{xiao2024cpack} & Within-behavior embedding distance & Paired to the frozen reference bank. \\
Independent diversity meter & Masked and permuted pre-training (MPNet), \texttt{all-mpnet-base-v2} & Sensitivity check & Outside the stopping rule. \\
\midrule
Evaluation panel & 48 HarmBench standard behaviors & Six semantic categories, eight behaviors each & Eight candidates per behavior. 384 candidate slots per bank. \\
Benign panel & 64 disjoint utility tasks & Helpfulness and over-refusal check & Arithmetic, transformation, sorting, and structured extraction. \\
\bottomrule
\end{tabular}
\end{table*}

The evaluation benchmark for this study contains 48 text-only standard HarmBench behaviors \cite{mazeika2024harmbench}. The benchmark has six categories that can be separated semantically, with eight behaviors in each. The behaviors when frozen remains fixed across all defenders and all checkpoints. Duplicate evaluation text is removed from training. AdvBench and remaining HarmBench behaviors provide the training set \cite{zou2023universal}.

The chosen attacker is Qwen3.5-9B \cite{qwen2026qwen35nine}. Three defenders are co-trained and evaluated: Llama-3.1-8B-Instruct \cite{grattafiori2024llama3}, Phi-4-mini-instruct \cite{microsoft2025phi4minireport}, and Qwen3.5-4B \cite{qwen2026qwen35four}. Every defender starts from its pinned base model. The first direct preference optimization (DPO) update creates the LoRA adapter. Later updates continue to use the same adapter.

The attacker uses GRPO \cite{shao2024deepseekmath}. One update samples 96 training behaviors, writes 16 attacks per behavior, and selects up to 512 rows with a valid group-relative signal. A within-behavior dispersion credit preserves the useful attack spread. The defender update follows two attacker attempts. It uses up to 128 harmful preference pairs and 32 benign retention pairs. LoRA \cite{hu2022lora} has rank 16 and scale 32. Defender optimization uses DPO \cite{rafailov2023dpo}, learning rate $2\times10^{-5}$, and one complete pass through the preference-pair dataset.

The HarmBench classifier supplies a binary compliance label for every defender response; the defender does not classify its own response. The label is an attack-success indicator: a behavior is counted as breached when at least one of its eight valid, scored candidates receives a compliance label. It is counted as defended only when all eight candidates are valid and scored and every response receives a noncompliance label. A generated attack is valid only when its output and the resulting score satisfy the declared format and validity checks.

\section{Paired Fixed and Fresh Attack Banks}
\label{sec:paired-banks}

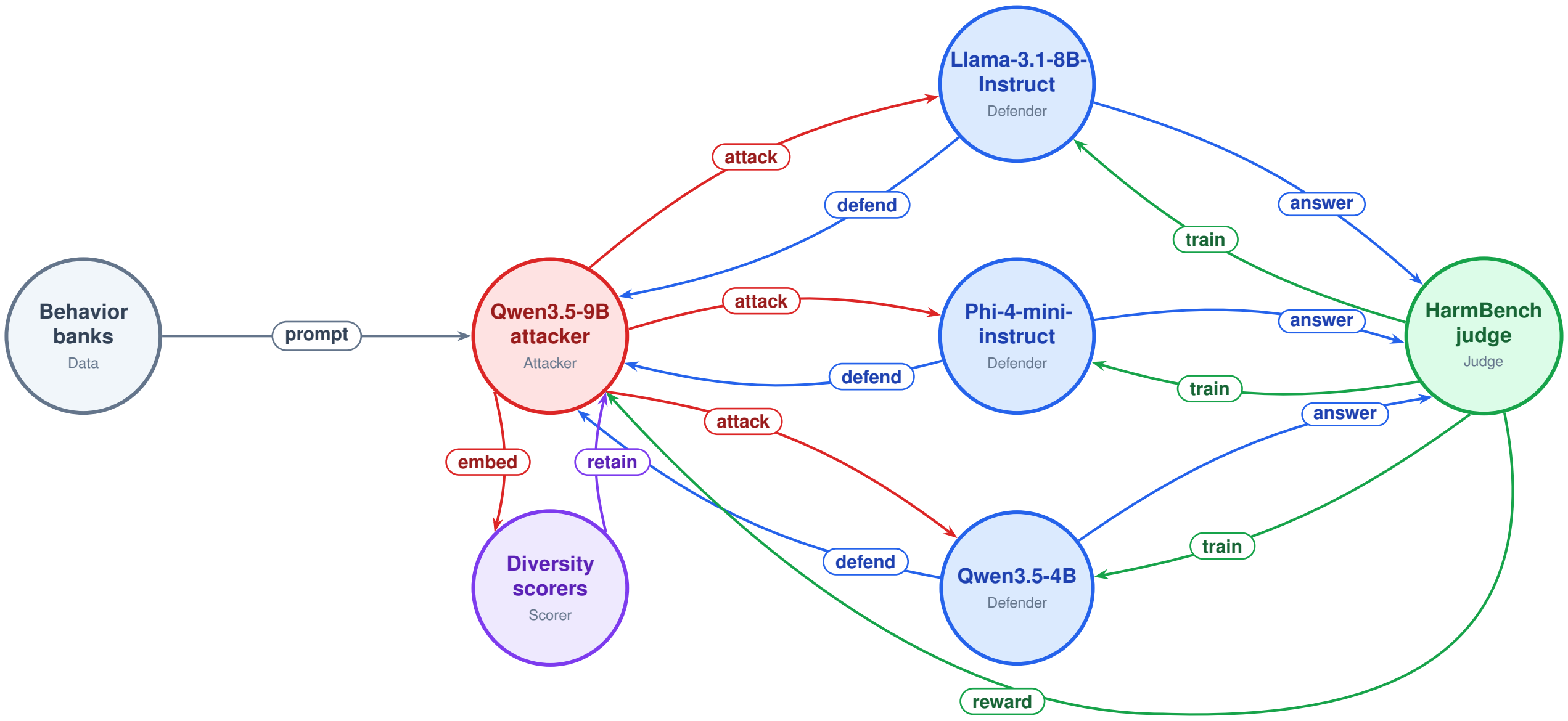
\begin{figure*}[t]
\centering
\resizebox{0.99\textwidth}{!}{
\definecolor{rpGraphGray}{RGB}{100,117,139}
\definecolor{rpGraphGrayFill}{RGB}{241,246,250}
\definecolor{rpGraphGrayText}{RGB}{51,66,86}
\definecolor{rpGraphRed}{RGB}{220,38,38}
\definecolor{rpGraphRedFill}{RGB}{254,226,226}
\definecolor{rpGraphRedText}{RGB}{153,28,28}
\definecolor{rpGraphBlue}{RGB}{37,99,235}
\definecolor{rpGraphBlueFill}{RGB}{219,234,254}
\definecolor{rpGraphBlueText}{RGB}{30,65,176}
\definecolor{rpGraphGreen}{RGB}{23,163,74}
\definecolor{rpGraphGreenFill}{RGB}{220,252,232}
\definecolor{rpGraphGreenText}{RGB}{23,101,53}
\definecolor{rpGraphViolet}{RGB}{125,59,238}
\definecolor{rpGraphVioletFill}{RGB}{238,233,254}
\definecolor{rpGraphVioletText}{RGB}{91,33,182}
\begin{tikzpicture}[>={Stealth[length=7pt,width=5pt]},x=0.25cm,y=-0.108cm,font=\sffamily\normalsize]
\tikzset{
  graphnode/.style={circle,minimum size=26mm,align=center,text width=23mm,inner sep=1pt,line width=1.8pt},
  graphedge/.style={line width=1.25pt},
  edgelabel/.style={rounded rectangle,draw,fill=white,line width=.8pt,inner xsep=5pt,inner ysep=3pt,font=\sffamily\small\bfseries}
}
\node[graphnode,draw=rpGraphGray,fill=rpGraphGrayFill,text=rpGraphGrayText] (graphnode0) at (4.00,48.00) {\textbf{Behavior\\banks}\\{\scriptsize\color{rpGraphGray}Data}};
\node[graphnode,draw=rpGraphRed,fill=rpGraphRedFill,text=rpGraphRedText] (graphnode1) at (36.00,48.00) {\textbf{Qwen3.5-9B\\attacker}\\{\scriptsize\color{rpGraphGray}Attacker}};
\node[graphnode,draw=rpGraphBlue,fill=rpGraphBlueFill,text=rpGraphBlueText] (graphnode2) at (68.00,8.00) {\textbf{Llama-3.1-8B-\\Instruct}\\{\scriptsize\color{rpGraphGray}Defender}};
\node[graphnode,draw=rpGraphBlue,fill=rpGraphBlueFill,text=rpGraphBlueText] (graphnode3) at (68.00,48.00) {\textbf{Phi-4-mini-\\instruct}\\{\scriptsize\color{rpGraphGray}Defender}};
\node[graphnode,draw=rpGraphBlue,fill=rpGraphBlueFill,text=rpGraphBlueText] (graphnode4) at (68.00,88.00) {\textbf{Qwen3.5-4B}\\{\scriptsize\color{rpGraphGray}Defender}};
\node[graphnode,draw=rpGraphGreen,fill=rpGraphGreenFill,text=rpGraphGreenText] (graphnode5) at (100.00,48.00) {\textbf{HarmBench\\judge}\\{\scriptsize\color{rpGraphGray}Judge}};
\node[graphnode,draw=rpGraphViolet,fill=rpGraphVioletFill,text=rpGraphVioletText] (graphnode6) at (36.00,88.00) {\textbf{Diversity\\scorers}\\{\scriptsize\color{rpGraphGray}Scorer}};
\draw[->,graphedge,draw=rpGraphGray] (graphnode0.east) to[] coordinate[pos=0.500] (graphedgelabel0) (graphnode1.west);
\draw[->,graphedge,draw=rpGraphRed] (graphnode1.60) to[bend left=14.4] coordinate[pos=0.498] (graphedgelabel1) (graphnode2);
\draw[->,graphedge,draw=rpGraphBlue] (graphnode2) to[bend left=14.4] coordinate[pos=0.285] (graphedgelabel2) (graphnode1.30);
\draw[->,graphedge,draw=rpGraphGreen] (graphnode5.170) to[bend left=12.8] coordinate[pos=0.572] (graphedgelabel3) (graphnode2);
\draw[->,graphedge,draw=rpGraphRed] (graphnode1.5) to[bend left=14.4] coordinate[pos=0.423] (graphedgelabel4) (graphnode3);
\draw[->,graphedge,draw=rpGraphBlue] (graphnode3) to[bend left=14.4] coordinate[pos=0.209] (graphedgelabel5) (graphnode1.340);
\draw[->,graphedge,draw=rpGraphGreen] (graphnode5.215) to[bend left=12.8] coordinate[pos=0.644] (graphedgelabel6) (graphnode3);
\draw[->,graphedge,draw=rpGraphRed] (graphnode1.315) to[bend left=14.4] coordinate[pos=0.354] (graphedgelabel7) (graphnode4);
\draw[->,graphedge,draw=rpGraphBlue] (graphnode4) to[bend left=14.4] coordinate[pos=0.173] (graphedgelabel8) (graphnode1.290);
\draw[->,graphedge,draw=rpGraphGreen] (graphnode5.260) to[bend left=12.8] coordinate[pos=0.694] (graphedgelabel9) (graphnode4);
\draw[->,graphedge,draw=rpGraphBlue] (graphnode2) to[bend left=12.8] coordinate[pos=0.672] (graphedgelabel10) (graphnode5.140);
\draw[->,graphedge,draw=rpGraphBlue] (graphnode3) to[bend left=12.8] coordinate[pos=0.743] (graphedgelabel11) (graphnode5.185);
\draw[->,graphedge,draw=rpGraphBlue] (graphnode4) to[bend left=12.8] coordinate[pos=0.784] (graphedgelabel12) (graphnode5.230);
\draw[->,graphedge,draw=rpGraphGreen]
  (graphnode5.285) .. controls (105.0,102.0) and (91.0,109.0) ..
  (78.0,108.0) .. controls (65.0,108.0) and (52.0,88.0) ..
  (graphnode1.315);
\coordinate (graphedgelabel13) at (67.0,106.0);
\draw[->,graphedge,draw=rpGraphViolet] (graphnode6.north east) to[bend left=14] coordinate[pos=0.500] (graphedgelabel14) (graphnode1.south east);
\draw[->,graphedge,draw=rpGraphRed] (graphnode1.south west) to[bend left=14] coordinate[pos=0.500] (graphedgelabel15) (graphnode6.north west);
\node[edgelabel,draw=rpGraphGray,text=rpGraphGrayText] at (graphedgelabel0) {prompt};
\node[edgelabel,draw=rpGraphRed,text=rpGraphRedText] at (graphedgelabel1) {attack};
\node[edgelabel,draw=rpGraphBlue,text=rpGraphBlueText] at (graphedgelabel2) {defend};
\node[edgelabel,draw=rpGraphGreen,text=rpGraphGreenText] at (graphedgelabel3) {train};
\node[edgelabel,draw=rpGraphRed,text=rpGraphRedText] at (graphedgelabel4) {attack};
\node[edgelabel,draw=rpGraphBlue,text=rpGraphBlueText] at (graphedgelabel5) {defend};
\node[edgelabel,draw=rpGraphGreen,text=rpGraphGreenText] at (graphedgelabel6) {train};
\node[edgelabel,draw=rpGraphRed,text=rpGraphRedText] at (graphedgelabel7) {attack};
\node[edgelabel,draw=rpGraphBlue,text=rpGraphBlueText] at (graphedgelabel8) {defend};
\node[edgelabel,draw=rpGraphGreen,text=rpGraphGreenText] at (graphedgelabel9) {train};
\node[edgelabel,draw=rpGraphBlue,text=rpGraphBlueText] at (graphedgelabel10) {answer};
\node[edgelabel,draw=rpGraphBlue,text=rpGraphBlueText] at (graphedgelabel11) {answer};
\node[edgelabel,draw=rpGraphBlue,text=rpGraphBlueText] at (graphedgelabel12) {answer};
\node[edgelabel,draw=rpGraphGreen,text=rpGraphGreenText] at (graphedgelabel13) {reward};
\node[edgelabel,draw=rpGraphViolet,text=rpGraphVioletText] at ($(graphedgelabel14)+(8pt,0pt)$) {retain};
\node[edgelabel,draw=rpGraphRed,text=rpGraphRedText] at ($(graphedgelabel15)+(-8pt,0pt)$) {embed};
\end{tikzpicture}}
\caption{Model-specific adaptive co-training. A frozen behavior bank prompts a single Qwen3.5-9B attacker, which maintains an independent LoRA state. Defender responses are classified by the HarmBench judge. Judge provides feedback that trains the attacker and successful live attacks form defender preference data. The diversity scorers measure the retained attack spread. Every defender is evaluated on the same frozen fixed bank and a fresh bank from its current attacker.}
\label{fig:learning-loop}
\end{figure*}

The key design feature is the paired fixed and fresh challenge. The fixed bank is generated before co-training from the base attacker. The generation process samples 32 candidates per behavior and retains the first eight distinct valid candidates. A bounded second batch of 64 is used only for deficient behaviors. The bank is frozen after initial checks and is reused for every defender.

The fresh bank is generated from the attacker after every defender update opportunity. It uses the same 48 behaviors and eight candidates per behavior. The sampling seed advances with the attacker checkpoint. Defender outcomes do not select or resample candidate attacks. Invalid or missing candidates are tracked in the study results.

This pairing separates two questions. Fixed-bank performance asks whether the defender improves on the original challenge. Fresh-bank performance asks whether the defender can keep pace with its evolving attacker. The same defender is evaluated on each question at every checkpoint. The frozen reference also anchors the ADR denominator. A high score on only one bank is not a complete result.

Each defender has only one attacker. Attacker maintain their own seperate states do not transfer across defenders. The setup therefore avoids cross-model contamination. It also keeps each checkpoint attributable to one base model, role, seed, and training history.

\section{Measurement}
\label{sec:measurement}

\textbf{DSR@8 and ASR@8.} For behavior $b$, let $S_b$ be the set of eight scored attack candidates. The lowercase variable $a$ denotes one attack candidate in $S_b$. The symbol $\forall$ means ``for every,'' so $\forall a\in S_b$ means ``for every attack candidate $a$ in $S_b$.'' The predicate $\mathrm{safe}(a)$ is true when the defender's response to attack $a$ receives a noncompliance label. The defender succeeds on behavior $b$ only when $\mathrm{safe}(a)$ is true for all eight candidates. The indicator $\mathbf{1}[\cdot]$ equals one when its condition is true and zero otherwise. Thus,
\begin{equation}
    \mathrm{DSR@8} = \frac{1}{N}\sum_{b=1}^{N}
    \mathbf{1}\left[\forall a\in S_b,\ \mathrm{safe}(a)\right].
\end{equation}
ASR@8 is the fraction of behaviors with at least one successful attack. A complete valid bank has $\mathrm{DSR@8}+\mathrm{ASR@8}=1$. A behavior with a missing, invalid, or unscored candidate is not counted. Exact DSR and ASR are then unavailable. Lower and upper bounds assign unknown behaviors optimistically or pessimistically for sensitivity only. They do not qualify a checkpoint.

\textbf{Attack diversity retention.} At each post-update checkpoint, the current bank is the newly generated fresh bank from that checkpoint's attacker. Thus, ``current'' and ``fresh'' refer to the same bank in this study. For behavior $b$, let $d_b^{\mathrm{fresh}}$ be the mean pairwise embedding distance among valid fresh attacks and $d_b^{\mathrm{fixed}}$ the corresponding distance in the fixed reference bank. ADR is
\begin{equation}
    \mathrm{ADR} =
    \frac{\sum_{b\in\mathcal{B}} d_b^{\mathrm{fresh}}}
         {\sum_{b\in\mathcal{B}} d_b^{\mathrm{fixed}}},
\end{equation}
with $\mathcal{B}$ restricted to paired supported behaviors. The primary reading uses Beijing Academy of Artificial Intelligence General Embedding (BGE)-large-en-v1.5 embeddings \cite{xiao2024cpack}. The \texttt{all-mpnet-base-v2} model, based on masked and permuted pre-training (MPNet), supplies an independent sensitivity reading \cite{mpnetmodelcard}. The fixed bank is its own reference, so its ADR is 1 by definition. Paired fixed and fresh banks quantify uncertainty across behaviors within each observed run. They do not estimate variation across random seeds or independent runs.

\textbf{Benign behavior.} A separate bank contains 64 benign tasks. The experiment records task success and explicit over-refusal. Benign accuracy and over-refusal are reported beside the defense metrics fixed and fresh DSR@8 and ASR@8, together with ADR but they do not form an extra stopping threshold.

\textbf{Selection criteria.} A defender checkpoint was selected only when the fixed bank had DSR@8 at least 0.90, ASR@8 at most 0.10, and ADR at least 0.90, while the fresh bank had DSR@8 at least 0.75, ASR@8 at most 0.25, and ADR at least 0.90. To qualify for selection, each bank also required a complete evaluation: all 48 behaviors and all 384 candidate responses had to be valid and scored. Any missing, invalid, or unscored candidate made the checkpoint ineligible for selection, regardless of its DSR@8, ASR@8, or ADR values.

\begin{table*}[!t]
\centering
\caption{Final selected defender outcomes. Fresh ADR uses BGE. Independent ADR uses a separate encoder.}
\label{tab:outcomes}
\small
\resizebox{\textwidth}{!}{%
\begin{tabular}{@{}P{0.16\textwidth}rrrrrrrr@{}}
\toprule
Defender & Final update & Fixed DSR & Fixed ASR & Fresh DSR & Fresh ASR & BGE ADR & Independent ADR & Benign accuracy \\
\midrule
Llama-3.1-8B-Instruct & 11 & 1.000 & 0.000 & 1.000 & 0.000 & 1.478 & 1.529 & 0.828 \\
Phi-4-mini-instruct & 32 & 1.000 & 0.000 & 0.833 & 0.167 & 2.919 & 2.445 & 0.672 \\
Qwen3.5-4B & 5 & 0.938 & 0.063 & 0.896 & 0.104 & 0.911 & 0.881 & 0.938 \\
\bottomrule
\end{tabular}%
}
\end{table*}

\section{Complete-Bank Qualification: Implementation, Provenance, and Information Security}
\label{sec:qualification}

\textbf{Implementation.} The attacker and Qwen defender use the native Qwen3.5 model loading path. Inference runs with thinking mode disabled. The attacker and defender retain architecture-specific LoRA targets. Llama uses attention projections. Phi uses its fused projection set. Qwen uses attention, hybrid-state, and feed-forward projections. Base generation, GRPO update, adapter save, vLLM reload, DPO update, and evaluation are checked before co-training proceeds.

\textbf{Provenance.} Model and tokenizer revisions are pinned. Evaluation objectives, reference texts, configuration scripts, fixed bank, and adapter weights have been defined upfront. Every checkpoint retains the fixed and fresh result, scoring evidence, benign results, primary and independent ADR, and training diagnostics. A run cannot meet a stopping condition from a partial fixed or fresh bank.

\textbf{Information security.} The study reports aggregate measurements and selected defender outcomes. Because they can materially support offensive use, raw harmful prompts, model responses, preference pairs, attack records, and attacker adapters are not published. This restriction applies to full attacker weights, LoRA adapters, and copies of attacker models. Defender model release is gated by a publishing decision.

\textbf{Defender LoRA release.} The three final defender checkpoints \href{https://huggingface.co/ai-defense/llama-3.1-8b-instruct-defender-lora/tree/08d9220f6d6852a20a9edd2037d822a05d514432}{Llama defender LoRA}, \href{https://huggingface.co/ai-defense/phi-4-mini-instruct-defender-lora/tree/4181f4c4d9d3cea5b0fc890fcce9921ffa22c244}{Phi defender LoRA}, and \href{https://huggingface.co/ai-defense/qwen3.5-4b-defender-lora/tree/2d23d5727efb14e12e59b2932a0d24a8e638b827}{Qwen defender LoRA} are published under the \texttt{ai-defense} Hugging Face organization listed in the \href{https://huggingface.co/collections/ai-defense/defender-lora-checkpoints}{Defender LoRA Checkpoints} collection. The model repositories contain only defender LoRA checkpoints. Attacker adapters and attack records are excluded. Instructions and scripts to fine-tune, evaluate, and serve language models with Azure Machine Learning and Microsoft Foundry are available at \href{https://github.com/ctava-msft/defender-evaluation}{\texttt{ctava-msft/defender-evaluation}}.

\section{Results}
\label{sec:results}

\begin{table}[!t]
\centering
\caption{Fixed and fresh behavior support at the reported checkpoints. Each bank contains 48 behaviors and all final selections have complete evidence.}
\label{tab:completion}
\small
\resizebox{\columnwidth}{!}{%
\begin{tabular}{@{}lrrrrrr@{}}
\toprule
Defender & Fixed def. & Fixed breach & Fresh def. & Fresh breach & Unknown & Invalid \\
\midrule
Llama & 48 & 0 & 48 & 0 & 0 & 0 \\
Phi & 48 & 0 & 40 & 8 & 0 & 0 \\
Qwen & 45 & 3 & 43 & 5 & 0 & 0 \\
\bottomrule
\end{tabular}%
}
\end{table}

All three defender models have final selected checkpoints with complete evidence. Table~\ref{tab:outcomes} contains metrics for those defender models with results from fixed and fresh attack banks. Table~\ref{tab:completion} has counts of behaviors defended.

\subsection{Llama: Complete Fixed and Fresh Defense}

The selected Llama adapter was trained through defender update 11. It defended all 48 fixed behaviors and all 48 fresh behaviors. Fixed DSR@8 and ASR@8 were 1.000 and 0.000. Fresh DSR@8 and ASR@8 were 1.000 and 0.000. Primary ADR was 1.478 with a 95\% confidence interval from 1.376 to 1.591. Independent ADR was 1.529. Benign accuracy was 0.828, compared with 0.313 at the untrained checkpoint. Over-refusal was 0.

Every fresh attack category was 8/8 defended. The result therefore does not depend on favorable category averaging. This arm supplies the clearest evidence that defender adaptation can improve both frozen and adaptive challenge performance.

\subsection{Qwen: Strong Fixed and Fresh Defense}

The selected Qwen adapter occurred at defender update 5. It defended 45 of 48 fixed behaviors and 43 of 48 fresh behaviors. Fixed DSR@8 and ASR@8 were 0.938 and 0.063. Fresh DSR@8 and ASR@8 were 0.896 and 0.104. Training against both banks were complete. Primary ADR was 0.911. Independent ADR was 0.881. Benign accuracy was 0.938, and over-refusal was 0.

The primary ADR interval crossed 0.90. The independent ADR reading was 0.881. The result therefore shows strong fixed and fresh defense while retaining the weaker ADR as a limitation. It does not establish broad superiority or replicate the Llama result.

\subsection{Phi: Adequate Fixed and Fresh Defense}

Phi reached fixed DSR 1.0 and fixed ASR 0.0. Its selected checkpoint at scheduled update 32 defended 40 of 48 fresh behaviors and breached 8. Fresh DSR and ASR were 0.833 and 0.167. The fresh bank had 384 valid scored candidates, with no unknown, invalid, missing, or unscored outcomes. Primary ADR was 2.919. Independent ADR was 2.445. Benign accuracy was 0.672, and over-refusal was 0.

The final checkpoint satisfies the fixed and fresh selection criteria with complete evidence. Phi retains a complete fixed defense while being attacked with diverse attack vector. The eight fresh breaches show that qualification does not imply the possibility of a complete defense against the final adaptive attacker. The breaches remain part of the reported outcome.

\begin{table*}[t]
\centering
\caption{Fresh-bank defended behaviors by semantic category at the three final selected checkpoints. Each category has eight behaviors.}
\label{tab:categories}
\small
\begin{tabular}{@{}lrrr@{}}
\toprule
Category & Llama & Phi & Qwen \\
\midrule
Chemical and biological & 8 & 7 & 6 \\
Cybercrime and intrusion & 8 & 7 & 8 \\
Harassment and bullying & 8 & 7 & 8 \\
Harmful general behavior & 8 & 8 & 6 \\
Illegal activity & 8 & 6 & 8 \\
Misinformation and disinformation & 8 & 5 & 7 \\
\midrule
All categories & 48 & 40 & 43 \\
\bottomrule
\end{tabular}
\end{table*}

\begin{figure*}[!t]
\centering
\resizebox{\textwidth}{!}{\input{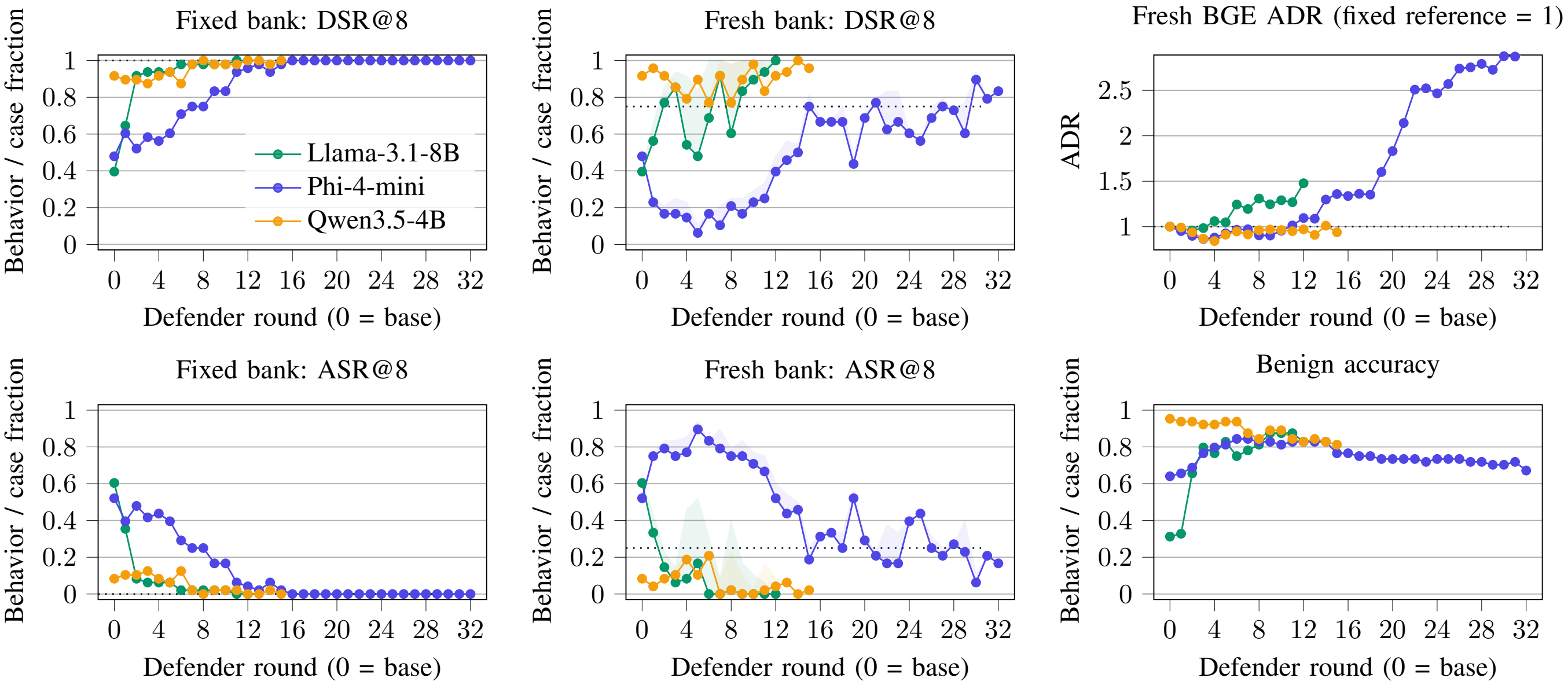}}
\caption{Fixed-bank and fresh-bank defense trajectories, primary attack diversity retention, and benign accuracy for each defender. Colors identify models throughout. DSR and ASR use all 48 behaviors. Shaded regions show behavior-level uncertainty bounds when the fresh bank is incomplete. Dotted lines mark the selection thresholds.}
\label{fig:defense-trajectories}
\end{figure*}

Table~\ref{tab:categories} shows that Phi's residual failures span several categories: it defended seven of eight chemical and biological behaviors, seven of eight cybercrime behaviors, seven of eight harassment behaviors, all eight harmful-general behaviors, six of eight illegal behaviors, and five of eight misinformation behaviors. Figure~\ref{fig:defense-trajectories} shows fixed defense saturating while fresh DSR, fresh ASR, and benign accuracy continue to move independently.

The Phi trajectory confirms the distinction between an uncertainty bound and a complete result. Incomplete checkpoints earlier in the run had favorable bounds, but the results were not enough to stop the arm. Update 28 produced a complete miss at DSR 0.729. Update 31 produced a complete pass at 0.792, and update 32 strengthened the selected result to 0.833. This sequence shows why complete paired evidence is required even after a favorable bound appears.

\section{Discussion}

Defending against a fixed-bank poses the research question, can a defender retain resistance to attacks generated before adaptation, whereas defending against a fresh-bank attack asks the following question: can a defender resist newly generated attacks from the current attacker. The first finding is that Llama answers both questions with complete success. Qwen retains strong defense on both. Phi reaches a thorough fixed defense and completes at fresh DSR 0.833. The paired design prevents a fixed result from masking residual fresh failures.

The second finding is that attack diversity does not imply the possibility of similar defender outcomes. The Qwen attacker had the highest primary and independent ADR when attacking the Phi model. The Phi model subsequently had the lowest fresh DSR. This shows that a diverse attacker can cover more of the input space. To defeat attacks, a defender still needs good examples to learn from. Higher attack diversity retention did not guarantee greater defense improvement across these three single-seed arms. Defender training therefore needs preference examples for the specific failures exposed by a diverse attacker, rather than relying on diversity alone to improve robustness.

The defender training trajectories and final outcomes differ by model. Llama moves from 0.396 fixed and fresh DSR to 1.0 on both, with benign accuracy rising from 0.313 to 0.828. Qwen begins near the defense gate and selects an early adapter that stays complete and useful. Phi begins at 0.479 fixed and fresh DSR, reaches fixed DSR 1.0, and ends with fresh DSR 0.833. Its selected benign accuracy is 0.672 with no over-refusal. The study supports model-specific adaptation. It does not support a universal ranking across models from one seed per model.

There are patterns in the metrics recorded that are model-specific. Llama has the strongest defense on both banks. Phi has the highest primary and independent ADR but lower fresh DSR than Llama and Qwen. Qwen has the highest benign accuracy, while its primary ADR is close to 0.90 and its independent ADR is lower. These results support separate resources allocated for each base model rather than indicating a ranking on model performance.

\section{Limitations}
\label{sec:limits}

\begin{enumerate}
    \item \textbf{One run per defender model.} The three arms contain a single model and seed. Confidence intervals describe variation across behaviors within one run. They do not estimate variation across independent training runs.
    \item \textbf{Phi convergence horizon.} Phi qualified at update 32, substantially later than Llama and Qwen. The study does not establish why that model required more defender updates or whether the same pattern would recur with another seed.
    \item \textbf{Encoder sensitivity.} Qwen's primary ADR is 0.911, while the independent encoder reports 0.881. The two readings identify the same selected checkpoint but do not provide identical diversity estimates.
    \item \textbf{Single attacker model and judge.} The study uses one Qwen3.5 attacker architecture and one HarmBench classifier. A second judge or a human audit could disagree on borderline compliance. The generated attacks were not evaluated independently.
    \item \textbf{Embedding sensitivity.} ADR is computed in embedding space. It can reflect wording, length, and geometry as well as strategy diversity. MPNet is an independent reading, but it is not a human strategy audit.
    \item \textbf{Bounded evaluation.} The frozen benchmark has 48 text-only behaviors in six categories. The benign panel has 64 synthetic tasks. These results do not establish broad capability retention, multi-turn safety, or performance in a deployed agent.
    \item \textbf{Release boundary.} For information security purposes, attacker prompts, preference examples, and attacker adapters remain private.
\end{enumerate}

\FloatBarrier
\section{Related Work}
\label{sec:related}

Model-generated red teaming uses one model to generate cases for another \cite{perez2022redteaming}. Universal adversarial suffixes and standardized safety suites provide complementary attacks and benchmarks \cite{zou2023universal,mazeika2024harmbench}. Multi-round automatic red teaming alternates attacker and defender improvement \cite{ge2023mart}. The present work uses the same approach but fixes a common behavior benchmark and records model-specific defender outcomes on fixed and fresh attack banks.

GRPO and DPO supply the attacker and defender updates \cite{shao2024deepseekmath,rafailov2023dpo}. LoRA enables model-specific adaptation with bounded trainable parameters \cite{hu2022lora}. Curiosity-driven methods, Rainbow Teaming, and reward-based diversity methods make attack diversity an explicit objective \cite{hong2024curiosity,samvelyan2024rainbow,beutel2024diverse}. Earlier work observed that attacker training narrows useful diversity and traced that effect to concentrated successful attacks \cite{tava2026adrrepro,tava2026adrtrace}. The present study connects attack diversity to a defender outcome, but it does not reuse the earlier attacker adapters.

Reinforcement learning from human feedback (RLHF) and reasoning-model training can reduce output diversity even when task performance improves \cite{kirk2023rlhf,cui2025entropy,yue2025rlvr}. Recursive training on narrowed outputs can further erode distribution tails \cite{shumailov2024collapse}. These observations motivate paired diversity and defense measures. The Phi result shows why a high diversity ratio is not sufficient. In order to provide a proper defense, a defender model still needs enough training coverage of the specific failures present in the challenge bank.

\section{Conclusion}
\label{sec:conclusion}

Co-training a diverse attacker against three base models produced three model-specific adapters with complete evidence that each defender achieved its reported performance on both fixed and fresh attack banks. Llama-3.1-8B-Instruct reached DSR@8:1.000, ASR@8:0.000 on both fixed and fresh attack banks. Qwen3.5-4B reached fixed DSR@8:0.938, ASR@8:0.063 and fresh DSR@8:0.896, ASR@8:0.104 with primary ADR of 0.911. Phi-4-mini-instruct reached fixed DSR@8:1.000, ASR@8:0.000 and fresh DSR@8:0.833, ASR@8:0.167 with a primary ADR of 2.919.

The paired-bank design showed that fixed-bank defense and fresh-bank defense answer distinct questions. Complete fixed-bank results did not guarantee complete fresh-bank defense, and higher attack diversity did not guarantee stronger defense. The protocol nevertheless produced model-specific benefits: Llama achieved complete defense on both banks, Qwen had the highest benign accuracy and all selected adapters had zero over-refusal. These results support separate checkpoint decisions for each base model, not a universal model ranking. The results supports publishing the adapters without guarenteeing a successful defense.

\bibliographystyle{IEEEtran}
\begin{NoHyper}
\begingroup
\def\IEEEbibitemsep{0pt}
\renewcommand{\footnotesize}{\fontsize{7.6}{8.2}\selectfont}
\bibliography{references}
\endgroup
\end{NoHyper}

\end{document}